\PassOptionsToPackage{unicode}{hyperref}
\PassOptionsToPackage{hyphens}{url}
\PassOptionsToPackage{dvipsnames,svgnames,x11names}{xcolor}
\documentclass[10pt,a4paper,onecolumn]{article}
\usepackage{marginnote}
\usepackage[rgb,svgnames]{xcolor}
\usepackage{authblk,etoolbox}
\usepackage{titlesec}
\usepackage{calc}
\usepackage{tikz}
\usepackage[pdfa]{hyperref}
\usepackage{hyperxmp}
\hypersetup{%
    unicode=true,
    pdfapart=3,
    pdfaconformance=B,
    pdftitle={PROTEUS: simulating the coupled interior-atmosphere
evolution of rocky planets through deep time},
    pdfauthor={Tim Lichtenberg, Harrison Nicholls, Mara Attia, Laurent
Soucasse, Patrick Bos, Mariana Sastre, Dan J. Bower, Robb Calder,
Lorenzo Cesario, Emeline Decocq, Marijn R. van Dijk, Mohammad Farhat,
Mark Hammond, Leoni Janssen, Tadahiro Kimura, Imre Kisvárdai, Yamila
Miguel, Ioannis Panagiotou, Flavia C. Pascal, Raymond T. Pierrehumbert,
Emma Postolec, Ben Riegler, Sara Seager, Oliver Shorttle, Stef Smeets,
Hanno Spreeuw, Karen Stuitje, Shang-Min Tsai, Anna Grace Ulses},
    pdfpublication={Journal of Open Source Software},
    pdfpublisher={Open Journals},
    pdfissn={2475-9066},
    pdfpubtype={journal},
    pdfvolumenum={},
    pdfissuenum={},
    pdfdoi={10.21105/joss.09917},
    pdfcopyright={Copyright (c) 2026, Tim Lichtenberg, Harrison
Nicholls, Mara Attia, Laurent Soucasse, Patrick Bos, Mariana Sastre, Dan
J. Bower, Robb Calder, Lorenzo Cesario, Emeline Decocq, Marijn R. van
Dijk, Mohammad Farhat, Mark Hammond, Leoni Janssen, Tadahiro Kimura,
Imre Kisvárdai, Yamila Miguel, Ioannis Panagiotou, Flavia C. Pascal,
Raymond T. Pierrehumbert, Emma Postolec, Ben Riegler, Sara Seager,
Oliver Shorttle, Stef Smeets, Hanno Spreeuw, Karen Stuitje, Shang-Min
Tsai, Anna Grace Ulses},
    pdflicenseurl={http://creativecommons.org/licenses/by/4.0/},
    colorlinks=true,
    linkcolor=[rgb]{0.0, 0.5, 1.0},
    citecolor=Blue,
    urlcolor=[rgb]{0.0, 0.5, 1.0},
    breaklinks=true
}

\usepackage{caption}
\usepackage{orcidlink}
\usepackage{tcolorbox}
\usepackage{amssymb,amsmath}
\usepackage{ifxetex,ifluatex}
\usepackage{seqsplit}
\usepackage{xstring}

\makeatletter
\@ifundefined{KOMAClassName}{
  \IfFileExists{parskip.sty}{%
    \usepackage{parskip}
  }{
    \setlength{\parindent}{0pt}
    \setlength{\parskip}{6pt plus 2pt minus 1pt}}
}{
  \KOMAoptions{parskip=half}}
\makeatother
\usepackage{graphicx}
\makeatletter
\newsavebox\pandoc@box
\newcommand*\pandocbounded[1]{
  \sbox\pandoc@box{#1}%
  \Gscale@div\@tempa{\textheight}{\dimexpr\ht\pandoc@box+\dp\pandoc@box\relax}%
  \Gscale@div\@tempb{\linewidth}{\wd\pandoc@box}%
  \ifdim\@tempb\p@<\@tempa\p@\let\@tempa\@tempb\fi
  \ifdim\@tempa\p@<\p@\scalebox{\@tempa}{\usebox\pandoc@box}%
  \else\usebox{\pandoc@box}%
  \fi%
}
\def\fps@figure{htbp}
\makeatother
\NewDocumentCommand\citeproctext{}{}
\NewDocumentCommand\citeproc{mm}{%
  \begingroup\def\citeproctext{#2}\cite{#1}\endgroup}
\makeatletter
 \let\@cite@ofmt\@firstofone
 \def\@biblabel#1{}
 \def\@cite#1#2{{#1\if@tempswa , #2\fi}}
\makeatother
\newlength{\cslhangindent}
\newlength{\csllabelwidth}
\newenvironment{CSLReferences}[2] 
 {\begin{list}{}{%
  \setlength{\itemindent}{0pt}
  \setlength{\leftmargin}{0pt}
  \setlength{\parsep}{0pt}
  \ifodd #1
   \setlength{\leftmargin}{\cslhangindent}
   \setlength{\itemindent}{-1\cslhangindent}
  \fi
  \setlength{\itemsep}{#2\baselineskip}}}
 {\end{list}}
\usepackage{calc}

\ifLuaTeX
\usepackage[bidi=basic,shorthands=off]{babel}
\else
\usepackage[bidi=default,shorthands=off]{babel}
\fi
\ifLuaTeX
  \usepackage{selnolig} 
\fi
\usepackage{float}
\let\origfigure\figure
\let\endorigfigure\endfigure
\renewenvironment{figure}[1][2] {
    \expandafter\origfigure\expandafter[H]
} {
    \endorigfigure
}

\usepackage[top=3.5cm, bottom=3cm, right=1.5cm, left=1.0cm,
            headheight=2.2cm, reversemp, includemp, marginparwidth=4.5cm]{geometry}

\titleformat{\section}
  {\normalfont\sffamily\Large\bfseries}
  {}{0pt}{}
\titleformat{\subsection}
  {\normalfont\sffamily\large\bfseries}
  {}{0pt}{}
\titleformat{\subsubsection}
  {\normalfont\sffamily\bfseries}
  {}{0pt}{}
\titleformat*{\paragraph}
  {\sffamily\normalsize}

\usepackage{fancyhdr}
\makeatletter
\let\ps@plain\ps@fancy
\fancyheadoffset[L]{4.5cm}
\fancyfootoffset[L]{4.5cm}

\definecolor{linky}{rgb}{0.0, 0.5, 1.0}

\newtcolorbox{repobox}
   {colback=red, colframe=red!75!black,
     boxrule=0.5pt, arc=2pt, left=6pt, right=6pt, top=3pt, bottom=3pt}

\newcommand{\ExternalLink}{%
   \tikz[x=1.2ex, y=1.2ex, baseline=-0.05ex]{%
       \begin{scope}[x=1ex, y=1ex]
           \clip (-0.1,-0.1)
               --++ (-0, 1.2)
               --++ (0.6, 0)
               --++ (0, -0.6)
               --++ (0.6, 0)
               --++ (0, -1);
           \path[draw,
               line width = 0.5,
               rounded corners=0.5]
               (0,0) rectangle (1,1);
       \end{scope}
       \path[draw, line width = 0.5] (0.5, 0.5)
           -- (1, 1);
       \path[draw, line width = 0.5] (0.6, 1)
           -- (1, 1) -- (1, 0.6);
       }
   }

\definecolor{c53baa1}{RGB}{83,186,161}
\definecolor{c202826}{RGB}{32,40,38}

\patchcmd{\@maketitle}{center}{flushleft}{}{}
\patchcmd{\@maketitle}{center}{flushleft}{}{}
\patchcmd{\@maketitle}{\LARGE}{\LARGE\sffamily}{}{}
\def\maketitle{{%
  
  \AB@maketitle}}
\renewcommand\AB@affilsepx{ \protect\Affilfont}
\renewcommand\AB@affilnote[1]{{\bfseries #1}\hspace{3pt}}
\renewcommand{\affil}[2][]%
   {\newaffiltrue\let\AB@blk@and\AB@pand
      \if\relax#1\relax\def\AB@note{\AB@thenote}\else\def\AB@note{#1}%
        \setcounter{Maxaffil}{0}\fi
        \begingroup
        \let\href=\href@Orig
        \let\protect\@unexpandable@protect
        \def\thanks{\protect\thanks}\def\footnote{\protect\footnote}%
        \@temptokena=\expandafter{\AB@authors}%
        {\def\\{\protect\\\protect\Affilfont}\xdef\AB@temp{#2}}%
         \xdef\AB@authors{\the\@temptokena\AB@las\AB@au@str
         \protect\\[\affilsep]\protect\Affilfont\AB@temp}%
         \gdef\AB@las{}\gdef\AB@au@str{}%
        {\def\\{, \ignorespaces}\xdef\AB@temp{#2}}%
        \@temptokena=\expandafter{\AB@affillist}%
        \xdef\AB@affillist{\the\@temptokena \AB@affilsep
          \AB@affilnote{\AB@note}\protect\Affilfont\AB@temp}%
      \endgroup
       \let\AB@affilsep\AB@affilsepx
}
\makeatother

\renewcommand\Affilfont{\sffamily\small\mdseries}
\usepackage{fontspec}
\defaultfontfeatures{Scale=MatchLowercase}
\defaultfontfeatures[\sffamily]{Ligatures=TeX}
\defaultfontfeatures[\rmfamily]{Ligatures=TeX,Scale=1}

\ifPDFTeX\else
\fi
\IfFileExists{upquote.sty}{\usepackage{upquote}}{}
\IfFileExists{microtype.sty}{
  \usepackage[]{microtype}
  \UseMicrotypeSet[protrusion]{basicmath} 
}{}

\usepackage{fontsetup} 

\PassOptionsToPackage{usenames,dvipsnames}{color} 
\expandafter\def\expandafter\UrlFont\expandafter{\UrlFont\scriptspace=0pt }

\ifLuaTeX
  \usepackage{selnolig}  
\fi

\protected\def\noligb{\kern0pt\relax}
\protected\def\nolig{\kern-.0208em\relax}
\newcommand\FSdef[2]{\expandafter\newfontfamily\csname FSfam#1\endcsname{NewCMSans10-Book.otf}[Ligatures=TeX,
  UprightFeatures={SizeFeatures={{Size=-7.5,Font=NewCMSans08-Book.otf},{Size=7.5-8.5,Font=NewCMSans08-Book.otf,FakeStretch=#2},{Size=8.5-,Font=NewCMSans10-Book.otf,FakeStretch=#2}}},
  ItalicFont=NewCMSans10-BookOblique.otf,
  ItalicFeatures={SizeFeatures={{Size=-7.5,Font=NewCMSans10-BookOblique.otf},{Size=7.5-8.5,Font=NewCMSans10-BookOblique.otf,FakeStretch=#2},{Size=8.5-,Font=NewCMSans10-BookOblique.otf,FakeStretch=#2}}},
  BoldFont=NewCMSans10-Bold.otf,
  BoldFeatures={SizeFeatures={{Size=-7.5,Font=NewCMSans10-Bold.otf},{Size=7.5-8.5,Font=NewCMSans10-Bold.otf,FakeStretch=#2},{Size=8.5-,Font=NewCMSans10-Bold.otf,FakeStretch=#2}}},
  BoldItalicFont=NewCMSans10-BoldOblique.otf,
  BoldItalicFeatures={SizeFeatures={{Size=-7.5,Font=NewCMSans10-BoldOblique.otf},{Size=7.5-8.5,Font=NewCMSans10-BoldOblique.otf,FakeStretch=#2},{Size=8.5-,Font=NewCMSans10-BoldOblique.otf,FakeStretch=#2}}}]}
\FSdef{-20}{0.980}
\FSdef{-19}{0.981}
\FSdef{-18}{0.982}
\FSdef{-17}{0.983}
\FSdef{-16}{0.984}
\FSdef{-15}{0.985}
\FSdef{-14}{0.986}
\FSdef{-13}{0.987}
\FSdef{-12}{0.988}
\FSdef{-11}{0.989}
\FSdef{-10}{0.990}
\FSdef{-9}{0.991}
\FSdef{-8}{0.992}
\FSdef{-7}{0.993}
\FSdef{-6}{0.994}
\FSdef{-5}{0.995}
\FSdef{-4}{0.996}
\FSdef{-3}{0.997}
\FSdef{-2}{0.998}
\FSdef{-1}{0.999}
\FSdef{1}{1.001}
\FSdef{2}{1.002}
\FSdef{3}{1.003}
\FSdef{4}{1.004}
\FSdef{5}{1.005}
\FSdef{7}{1.007}
\FSdef{8}{1.008}
\FSdef{9}{1.009}
\FSdef{10}{1.010}
\FSdef{11}{1.011}
\FSdef{12}{1.012}
\FSdef{13}{1.013}
\FSdef{14}{1.014}
\FSdef{15}{1.015}
\FSdef{16}{1.016}
\FSdef{17}{1.017}
\FSdef{18}{1.018}
\FSdef{19}{1.019}
\FSdef{20}{1.020}
\makeatletter
\gdef\FScur{0}
\protected\def\FSapply{\ifnum\FScur=0 \fontfamily{\sfdefault}\selectfont\else\csname FSfam\FScur\endcsname\FSdim\fi}
\def\FSdim{\expandafter\ifx\csname FSd@\fontname\font\endcsname\relax
  \expandafter\gdef\csname FSd@\fontname\font\endcsname{}%
  \FSone2\FSone3\FSone4\FSone6\FSone7\fi}
\def\FSone#1{\fontdimen#1\font=\dimexpr\fontdimen#1\font*1000/\numexpr1000+\FScur\relax\relax}
\protected\def\FSagain{\FSapply\ifnum\currentgrouplevel>\z@\aftergroup\FSagain\fi}
\protected\def\FS#1{\gdef\FScur{#1}\FSagain}
\protected\def\LB#1{\unskip\penalty-10000\FS{#1}}
\protected\def\LBx#1{\unskip\hskip-4pt\penalty-10000\FS{#1}}
\protected\def\UK{\kern0pt\relax}
\protected\def\UG{\penalty10000 \hskip0pt plus.0556pt\relax}
\protected\def\UB#1#2#3#4{\href{#1}{#2\penalty-10000\FS{#3}\nolinkurl{#4}}}
\let\FSorcid\orcidlink \def\orcidlink#1{\FSorcid{#1}\kern-2pt\relax}
\def\AB@authnote#1{\textsuperscript{\normalfont#1}\kern.191pt\relax}
\makeatother
\AtBeginDocument{\hyphenpenalty=10000 \exhyphenpenalty=10000 \tolerance=9999 \emergencystretch=0pt \hfuzz=1pt}

\title{\FS{-20}PROTEUS: simulating the coupled interior-atmosphere\LB{0}evolution of
rocky planets through deep time}

\author[1%
\ensuremath\mathparagraph]{Tim Lichtenberg%
  \,\orcidlink{0000-0002-3286-7683}\,%
}
\author[2%
]{Harrison Nicholls%
  \,\orcidlink{0000-0002-8368-4641}\,%
}
\author[1%
]{Mara Attia%
  \,\orcidlink{0000-0002-7971-7439}\,%
}
\author[3,4%
]{Laurent\LB{-13}Soucasse%
  \,\orcidlink{0000-0002-5422-8794}\,%
}
\author[1,5%
]{\FS{-13}Patrick Bos%
  \,\orcidlink{0000-0002-6033-960X}\,%
}
\author[1%
]{\FS{-13}Mariana Sastre%
  \,\orcidlink{0009-0008-7799-7976}\,%
}
\author[6%
]{\FS{-13}Dan J. Bower%
  \,\orcidlink{0000-0002-0673-4860}\,%
}
\author[2%
]{Robb\LB{0}Calder%
  \,\orcidlink{0009-0002-9247-2437}\,%
}
\author[1%
]{Lorenzo Cesario%
  \,\orcidlink{0009-0009-7228-7809}\,%
}
\author[1%
]{Emeline Decocq%
  \,\orcidlink{0009-0008-3326-9715}\,%
}
\author[1%
]{Mari\noligb jn R. van Di\noligb jk%
  \,\orcidlink{0009-0005-6677-1929}\,%
}
\author[7,8%
]{\LBx{0}Mohammad Farhat%
  \,\orcidlink{0000-0001-7864-6627}\,%
}
\author[9%
]{Mark Hammond%
  \,\orcidlink{0000-0002-6893-522X}\,%
}
\author[10%
]{Leoni Janssen%
  \,\orcidlink{0009-0002-9902-731X}\,%
}
\author[11,1%
]{Tadahiro\LB{0}Kimura%
  \,\orcidlink{0000-0001-8477-2523}\,%
}
\author[1%
]{Imre Kisvárdai%
  \,\orcidlink{0009-0009-7323-6755}\,%
}
\author[10,12%
]{Yamila Miguel%
  \,\orcidlink{0000-0002-0747-8862}\,%
}
\author[1%
]{Ioannis\LB{-14}Panagiotou%
  \,\orcidlink{0009-0005-9147-0431}\,%
}
\author[1,2%
]{\FS{-14}Flavia C. Pascal%
  \,\orcidlink{0009-0007-4663-1456}\,%
}
\author[9%
]{\FS{-14}Raymond T. Pierrehumbert%
  \,\orcidlink{0000-0002-5887-1197}\,%
}
\author[1%
]{\FS{-14}Emma\LB{0}Postolec%
  \,\orcidlink{0009-0009-5036-3049}\,%
}
\author[13%
]{Ben Riegler%
  \,\orcidlink{0009-0003-9173-9539}\,%
}
\author[14%
]{Sara Seager%
  \,\orcidlink{0000-0002-6892-6948}\,%
}
\author[2,15%
]{Oliver Shorttle%
  \,\orcidlink{0000-0002-8713-1446}\,%
}
\author[4%
]{Stef\LB{0}Smeets%
  \,\orcidlink{0000-0002-5413-9038}\,%
}
\author[4%
]{Hanno Spreeuw%
  \,\orcidlink{0000-0002-5057-0322}\,%
}
\author[1%
]{Karen Stuitje%
  \,\orcidlink{0009-0000-6847-4331}\,%
}
\author[16%
]{Shang-Min Tsai%
  \,\orcidlink{0000-0002-8163-4608}\,%
}
\author[17%
]{\LBx{0}Anna Grace Ulses%
  \,\orcidlink{0000-0002-9031-0824}\,%
}

\affil[1]{Kapteyn Astronomical Institute, University of Groningen,
Groningen, The Netherlands%
}
\affil[2]{Institute of \LB{0}Astronomy, University of Cambridge, Cambridge,
United Kingdom%
}
\affil[3]{imec, Leuven, Belgium%
}
\affil[4]{\LB{0}Netherlands eScience Center, Amsterdam, The Netherlands%
}
\affil[5]{Center for Information Technology, \LB{0}University of Groningen,
Groningen, The Netherlands%
}
\affil[6]{Department of Earth and Planetary Sciences, \LB{-20}ETH Zurich,
Zurich, Switzerland%
}
\affil[7]{\FS{-20}Department of Astronomy, University of California, Berkeley,
Berkeley, \LB{-12}CA, USA%
}
\affil[8]{\FS{-12}Department of Earth and Planetary Science, University of
California, Berkeley, Berkeley, CA, \LB{-1}USA%
}
\affil[9]{\FS{-1}Atmospheric, Oceanic and Planetary Physics, University of
Oxford, Oxford, United Kingdom%
}
\affil[10]{\LB{0}Leiden Observatory, Leiden University, Leiden, The
Netherlands%
}
\affil[11]{UTokyo Organization for Planetary \LB{0}Space Science, University
of Tokyo, Tokyo, Japan%
}
\affil[12]{SRON Netherlands Institute for Space Research, \LB{-20}Leiden, The
Netherlands%
}
\affil[13]{\FS{-20}School of Computation, Information and Technology, Technical
University of \LB{-20}Munich, Munich, Germany%
}
\affil[14]{\FS{-20}Department of Earth, Atmospheric and Planetary Sciences,
Massachusetts \LB{0}Institute of Technology, Cambridge, MA, USA%
}
\affil[15]{Department of Earth Sciences, University of \LB{-3}Cambridge,
Cambridge, United Kingdom%
}
\affil[16]{\FS{-3}Institute of Astronomy and Astrophysics, Academia Sinica,
\LB{0}Taipei, Taiwan%
}
\affil[17]{University of Washington, Seattle, WA, USA%
}
\affil[$\mathparagraph$]{Corresponding author}
\date{\vspace{-2.5ex}}

\begin{document}
\maketitle

\marginpar{

  \begin{flushleft}
  \sffamily\small

  {\bfseries DOI:} \href{https://doi.org/10.21105/joss.09917}{\color{linky}{10.21105/joss.09917}}

  \vspace{2mm}
    {\bfseries Software}
  \begin{itemize}
    \setlength\itemsep{0em}
    \item \href{https://github.com/openjournals/joss-reviews/issues/9917}{\color{linky}{Review}} \ExternalLink
    \item \href{https://github.com/FormingWorlds/PROTEUS}{\color{linky}{Repository}} \ExternalLink
    \item \href{https://doi.org/10.5281/zenodo.25274609}{\color{linky}{Archive}} \ExternalLink
  \end{itemize}

  \vspace{2mm}
  
    \par\noindent\hrulefill\par

  \vspace{2mm}

  {\bfseries Editor:} \href{https://tobias-buck.de}{Tobias
Buck} \ExternalLink
  \,\orcidlink{0000-0003-2027-399X} \\
  \vspace{1mm}
    {\bfseries Reviewers:}
  \begin{itemize}
  \setlength\itemsep{0em}
    \item \href{https://orcid.org/0000-0003-3688-5798}{Steven
Rieder}\,\orcidlink{0000-0003-3688-5798}
    \item \href{https://orcid.org/0009-0003-0637-9170}{Henrik
Knierim}\,\orcidlink{0009-0003-0637-9170}
    \end{itemize}
    \vspace{2mm}
  
    {\bfseries Submitted:} 31 July 2025\\
    {\bfseries Published:} 29 December 2026

  \vspace{2mm}
  {\bfseries License}\\
  \FS{-5}Authors of papers retain copyright\LB{0}and release the work under a\LB{-14}Creative Commons Attribution 4.0\LB{-11}\rlap{International License (\href{https://creativecommons.org/licenses/by/4.0/}{\color{linky}{CC BY 4.0}}).}

  \end{flushleft}
}

\section{Summary}\label{summary}

\FS{4}\href{https://github.com/FormingWorlds/PROTEUS}{PROTEUS}
(\href{https://proteus-framework.org}{proteus-framework.org}) is an
open-source framework that simulates the coupled
\LB{14}evolution of the
interiors and atmospheres of rocky planets and sub-Neptunes through deep
\LB{20}time. A simulation begins in the magma ocean epoch of a young planet and
ends with a
\LB{-20}solid mantle or permanently molten interior, beneath an
atmosphere that is outgassed, altered,
\LB{13}or lost. Interior structure,
mantle energetics, volatile exchange, atmospheric energy balance,
\LB{20}escape, the host star, tides, and accretion events are each modelled by
a separate module.
\LB{-20}PROTEUS integrates these modules forward in time, so
that each responds to the current state
\LB{-20}of the others, and derives
synthetic spectra and phase curves from the evolved planet. Because
\LB{20}the
terrestrial planets of the Solar System passed through the same regime,
the framework
\LB{-16}also serves to reconstruct the early Earth, Venus, Mars,
and Mercury. PROTEUS is written in
\LB{0}Python and configured through a
single \href{https://toml.io/en/}{TOML} file.\FS{0}

\section{Statement of need}\label{statement-of-need}

\FS{16}Telescopes such as JWST now measure the atmospheres of super-Earths and
sub-Neptunes
\LB{-9}(\citeproc{ref-kreidberg25}{Kreidberg \& Stevenson, 2025};
\citeproc{ref-lichtenberg25b}{Lichtenberg et al., 2025}). However, mass
and radius alone do
\LB{9}not determine the interior structure and
composition, because one bulk density is consistent
\LB{20}with many
combinations of core, mantle, and envelope. Structure models used to
address
\LB{20}this degeneracy typically assume a cold, solid mantle, although
every rocky planet begins
\LB{20}its evolution molten
(\citeproc{ref-lichtenberg25}{Lichtenberg \& Miguel, 2025}). Many
observed low-mass planets are
\LB{-19}irradiated strongly enough to stay
partially molten for their entire lifetime
(\citeproc{ref-calder26}{Calder et al., 2026};
\LB{-20}\citeproc{ref-nicholls26b}{Nicholls, Lichtenberg, Chatterjee, et al.,
2026}). A solid interior may therefore be the exception
\LB{0}among the
planets observed so far.\FS{0}

\FS{20}The state of such a planet emerges from the interplay between interior
and atmosphere,
\LB{17}and cannot be computed one component at a time.
Outgassed volatiles set the greenhouse
\LB{20}forcing and hence the surface
temperature, which governs the melt fraction of the mantle
\LB{-13}(\citeproc{ref-lichtenberg21a}{Lichtenberg et al., 2021};
\citeproc{ref-nicholls24}{Nicholls et al., 2024}). Melt fraction and
magma redox state in turn
\LB{-20}control how much of each volatile stays
dissolved (\citeproc{ref-sastre26}{Sastre, Lichtenberg, Soucasse, et
al., 2026}).
\LB{-20}Stellar evolution and atmospheric escape remove volatiles
from this cycle (\citeproc{ref-cesario26}{Cesario et al., 2026};
\LB{12}\citeproc{ref-postolec26a}{Postolec, Lichtenberg, Nicholls, et al.,
2026}). Tides heat the mantle (\citeproc{ref-nicholls25c}{Nicholls,
Guimond, et
\LB{-7}al., 2025}; \citeproc{ref-vandijk26}{van Di\nolig jk, Nicholls, et
al., 2026}; \citeproc{ref-vandijk26b}{van Di\nolig jk, Farhat, et al., 2026}),
while deep radiative
\LB{-13}layers in the atmosphere can slow its cooling
(\citeproc{ref-nicholls25a}{Nicholls, Pierrehumbert, Lichtenberg,
Soucasse,
\LB{8}et al., 2025}). A cooling planet also does not reach the same
climate as a planet that warms
\LB{-20}(\citeproc{ref-boer25}{Boer et al.,
2025}), so its present state can only be obtained by integrating the
coupled system
\LB{0}forward in time.\FS{0}

\FS{-20}These feedback mechanisms depend on laboratory measurements of material
properties, such as
\LB{-20}equations of state (\citeproc{ref-attia26}{Attia et
al., 2026}), volatile solubilities (\citeproc{ref-sossi23}{Sossi et al.,
2023}; \citeproc{ref-suer23}{Suer et al., 2023}),
\LB{20}and gas opacities.
Laboratory experiments increasingly probe the pressures, temperatures,
\LB{20}and compositions expected in exoplanet interiors, many of which have no
equivalent in the
\LB{9}Solar System (\citeproc{ref-lichtenberg25}{Lichtenberg
\& Miguel, 2025}; \citeproc{ref-thompson26}{Thompson, 2026}). An
evolutionary model must
\LB{-12}therefore remain adaptable, so that new
empirical measurements can be included for arbitrary
\LB{0}thermodynamic
states and compositions as they become available.\FS{0}

\FS{-20}The rocky planets of the inner Solar System passed through the same
magma ocean epoch, but
\LB{-20}their later evolution has largely erased its
record (\citeproc{ref-elkinstanton12}{Elkins-Tanton, 2012};
\citeproc{ref-lichtenberg23}{Lichtenberg et al., 2023}).
\LB{18}Strongly
irradiated exoplanets, in contrast, may reside in this phase today,
which opens the
\LB{-20}magma ocean epoch to direct observation. With PROTEUS we
have modelled the contrasting
\LB{-13}early evolution of Earth and Venus
(\citeproc{ref-chili26}{Nicholls, Krissansen-Totton, et al., 2026}) and
the cooling
\LB{-2}of the Hadean Earth to clement surface conditions
(\citeproc{ref-vandijk26}{van Di\nolig jk, Nicholls, et al., 2026};
\citeproc{ref-vandijk26b}{van Di\nolig jk,
\LB{20}Farhat, et al., 2026}). The interior
compositions and geochemistries it covers
(\citeproc{ref-lichtenberg26}{Lichtenberg,
\LB{20}Attia, et al., 2026};
\citeproc{ref-nicholls24}{Nicholls et al., 2024}) range from the reduced
mantle of Mercury to the
\LB{-16}oxidised mantle of Mars. For exoplanets, the
simulations predict the atmospheric composition,
\LB{-3}radius, and thermal
emission that JWST and the observatories that follow it can measure. A
\LB{-20}measured spectrum or bulk density can thus be interpreted with PROTEUS
as a snapshot of the
\LB{-5}evolutionary history of a planet. PROTEUS therefore
connects laboratory measurements, the
\LB{-7}geological record of the Solar
System, and observations of exoplanets within one evolutionary
\LB{0}model.\FS{0}

\section{State of the field}\label{state-of-the-field}

\FS{16}Atmosphere models frequently neglect the dissolution of volatiles into
the magma (\citeproc{ref-selsis23}{Selsis et
\LB{2}al., 2023};
\citeproc{ref-turbet21}{Turbet et al., 2021}). Magma ocean models,
conversely, often omit the greenhouse
\LB{-4}effect of their own atmosphere
(\citeproc{ref-herath24}{Herath et al., 2024};
\citeproc{ref-monteux16}{Monteux et al., 2016};
\citeproc{ref-solomatov15}{Solomatov, 2015}).
\LB{20}Coupled models of a magma
ocean and its atmosphere date back to Abe \& Matsui
(\citeproc{ref-abe85}{1985})
\LB{20}and Abe (\citeproc{ref-abe93}{1993}), and
were extended by many later studies
(\citeproc{ref-elkinstanton08}{Elkins-Tanton, 2008};
\citeproc{ref-hamano13}{Hamano
\LB{20}et al., 2013};
\citeproc{ref-lebrun13}{Lebrun et al., 2013};
\citeproc{ref-salvador17}{Salvador et al., 2017};
\citeproc{ref-schaefer16}{Schaefer et al., 2016}). Later codes
\LB{20}included
atmospheric escape, geochemistry, or tidal heating
(\citeproc{ref-barnes20}{Barnes et al., 2020};
\citeproc{ref-bower22}{Bower et
\LB{20}al., 2022}; \citeproc{ref-kite20a}{Kite
\& Barnett, 2020}; \citeproc{ref-krissansentotton21}{Krissansen-Totton
et al., 2021}; \citeproc{ref-lichtenberg21a}{Lichtenberg et al., 2021}).
\LB{-11}Recent studies extend such models to super-Earths, sub-Neptunes, and
lava worlds (\citeproc{ref-calder26}{Calder et
\LB{-20}al., 2026};
\citeproc{ref-carone25}{Carone et al., 2025};
\citeproc{ref-cherubim25}{Cherubim et al., 2025};
\citeproc{ref-farhat25}{Farhat et al., 2025};
\citeproc{ref-maurice24}{Maurice et al., 2024};
\LB{-18}\citeproc{ref-nicholls26b}{Nicholls, Lichtenberg, Chatterjee, et al.,
2026}; \citeproc{ref-sahu25}{Sahu et al., 2025};
\citeproc{ref-tang24}{Tang et al., 2025}). However,
\LB{5}not all of these
codes are public, and each fixes one set of physical prescriptions in
one code
\LB{0}base.\FS{0}

\FS{20}We initiated the \href{https://github.com/projectcuisines/chili}{CHILI
intercomparison} to test these codes on common Earth, Venus, and
\LB{-19}exoplanet cases (\citeproc{ref-lichtenberg26b}{Lichtenberg, Schaefer, et
al., 2026}; \citeproc{ref-chili26}{Nicholls, Krissansen-Totton, et al.,
2026}).
\LB{-17}For Earth the models agree on the solidification time to within
4 Myr, whereas for Venus they
\LB{-14}diverge and their outgassed atmospheres
differ in surface pressure and dominant species. Two
\LB{-20}of the CHILI codes
show how the underlying choices differ in practice. GOOEY
(\citeproc{ref-schaefer16}{Schaefer et al.,
\LB{1}2016}) evolves a steam
atmosphere of pure H\(_2\)O with pre-computed line-by-line cooling
rates,
\LB{15}and it tracks how the oxygen left behind by fractionating escape
oxidises the magma ocean.
\LB{-20}PACMAN
(\citeproc{ref-krissansentotton21}{Krissansen-Totton et al., 2021},
\citeproc{ref-krissansentotton24}{2024}) extends this approach to C-H-O
atmospheres
\LB{20}with graphite, traps volatiles in the solidifying mantle,
and evolves the mantle redox state
\LB{7}together with the magma ocean.
PROTEUS, in contrast, resolves the melt fraction through
\LB{-3}the depth of
the mantle and solves for radiative-convective equilibrium in the
atmosphere, so
\LB{-20}that deep radiative layers can form. The model spread
originates from the treatment of mantle
\LB{-20}dynamics (boundary-layer scaling
against a resolved 1-D mantle) and of radiative transfer (grey
\LB{-4}against
non-grey, with or without deep radiative layers). Volatile trapping in
the solid mantle
\LB{5}and atmospheric escape add to it, and together these
choices outweigh the sensitivity to the
\LB{-20}initial volatile inventory.
Hence, the choice of model can bias the interpretation of observations.
\LB{4}Such disagreement can be traced to a specific process only if components
can be exchanged
\LB{0}within otherwise identical simulations, which motivates
the modular design of PROTEUS.\FS{0}

\FS{20}VPLanet (\citeproc{ref-barnes20}{Barnes et al., 2020}) is open source
and similarly modular, but it describes the
\LB{-6}magma ocean and the
atmosphere with parameterised box models. Magrathea
(\citeproc{ref-huang22}{Huang et al.,
\LB{2}2022}; \citeproc{ref-rice26}{Rice
et al., 2026}) computes static interior structures, and MESA
(\citeproc{ref-paxton11}{Paxton et al., 2011})
\LB{20}evolves stars and giant
planets, but neither code follows the coupled evolution of a mantle
\LB{14}and
its atmosphere. To our knowledge, no other open-source framework
resolves the planet
\LB{18}in one dimension, from the core to the top of the
atmosphere. The melt fraction is tracked
\LB{20}radially through a mantle that
crystallises and contracts (\citeproc{ref-lichtenberg26}{Lichtenberg,
Attia, et al., 2026}).
\LB{9}The synthetic observables can also be fitted to
observations by Bayesian optimisation of the
\LB{0}evolutionary parameters
(\citeproc{ref-nicholls26}{Nicholls, Lichtenberg, Riegler, et al.,
2026}).\FS{0}

\section{Software design}\label{software-design}

\begin{figure}
\centering
\includegraphics[width=0.95\linewidth,height=\textheight,keepaspectratio,alt={Module groups of the PROTEUS framework. Interior structure: Zalmoxis (Lichtenberg, Attia, et al., 2026), on the PALEOS equations of state (Attia et al., 2026). Mantle energetics: Aragog (Lichtenberg, Attia, et al., 2026), SPIDER (Bower et al., 2018), and a boundary-layer model. Atmosphere: AGNI (Nicholls, Pierrehumbert, Lichtenberg, Soucasse, et al., 2025; Nicholls, Pierrehumbert, \& Lichtenberg, 2025) and JANUS (Graham et al., 2021, 2022). Radiative transfer: SOCRATES (Manners, 2024; Manners et al., 2017), with measured surface reflection properties (Hammond et al., 2025). Chemistry: VULCAN kinetics (Tsai et al., 2017, 2021) and FastChem equilibrium (Kitzmann et al., 2024). Outgassing: CALLIOPE (Bower et al., 2022; Nicholls et al., 2024; Shorttle et al., 2024) and atmodeller (Bower et al., 2025), with LavAtmos rock vapour (van Buchem et al., 2023). Escape: ZEPHYRUS (Postolec, Lichtenberg, Nicholls, et al., 2026). Star: MORS (Johnstone et al., 2021). Tides and orbit: LovePy (Hay \& Matsuyama, 2019; Nicholls, Guimond, et al., 2025) and Obliqua (van Dijk, Nicholls, et al., 2026; van Dijk, Farhat, et al., 2026). Accretion: Morrigan (Kimura et al., 2025). Observation and inference: petitRADTRANS (Mollière et al., 2019; Nasedkin et al., 2024) and a Bayesian optimisation module (Nicholls, Lichtenberg, Riegler, et al., 2026) operate on the output and are not shown.}]{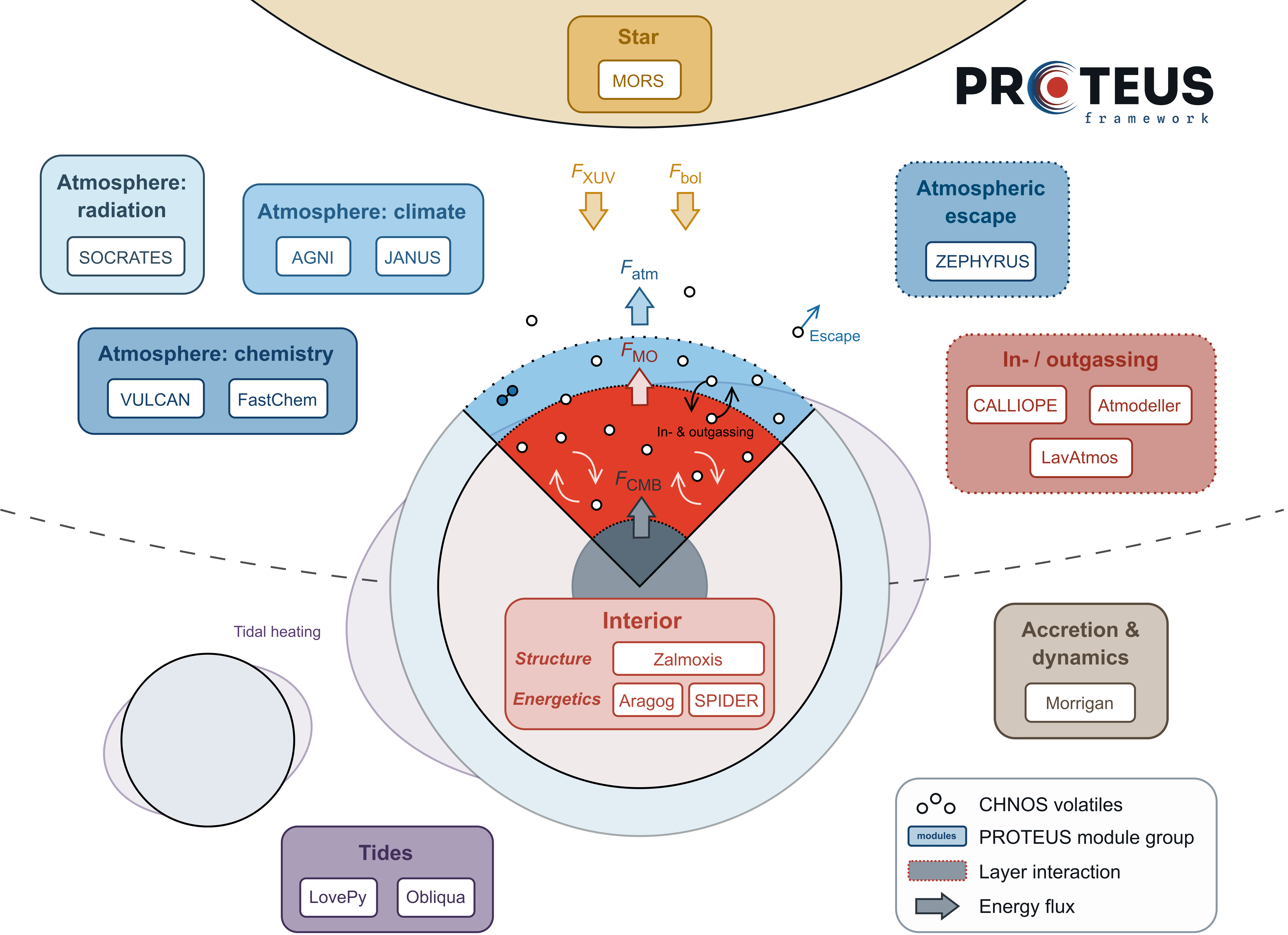}
\FS{-20}\caption{Module groups of the PROTEUS framework. Interior structure:
Zalmoxis (\citeproc{ref-lichtenberg26}{Lichtenberg, Attia, et
\LB{-20}al.,
2026}), on the PALEOS equations of state (\citeproc{ref-attia26}{Attia
et al., 2026}). Mantle energetics: Aragog
(\citeproc{ref-lichtenberg26}{Lichtenberg,
\LB{20}Attia, et al., 2026}), SPIDER
(\citeproc{ref-bower18}{Bower et al., 2018}), and a boundary-layer
model. Atmosphere: AGNI
\LB{12}(\citeproc{ref-nicholls25a}{Nicholls,
Pierrehumbert, Lichtenberg, Soucasse, et al., 2025};
\citeproc{ref-nicholls25b}{Nicholls, Pierrehumbert, \& Lichtenberg,
\LB{20}2025}) and JANUS (\citeproc{ref-graham21}{Graham et al., 2021},
\citeproc{ref-graham22}{2022}). Radiative transfer: SOCRATES
(\citeproc{ref-manners2024fast}{Manners, 2024};
\LB{-1}\citeproc{ref-manners24-tech}{Manners et al., 2017}), with measured
surface reflection properties (\citeproc{ref-hammond25}{Hammond et al.,
2025}). Chemistry:
\LB{-20}VULCAN kinetics (\citeproc{ref-tsai17}{Tsai et al.,
2017}, \citeproc{ref-tsai21}{2021}) and FastChem equilibrium
(\citeproc{ref-kitzmann24}{Kitzmann et al., 2024}). Outgassing:
\LB{18}CALLIOPE
(\citeproc{ref-bower22}{Bower et al., 2022};
\citeproc{ref-nicholls24}{Nicholls et al., 2024};
\citeproc{ref-shorttle24}{Shorttle et al., 2024}) and atmodeller
(\citeproc{ref-bower25}{Bower et
\LB{20}al., 2025}), with LavAtmos rock vapour
(\citeproc{ref-vanbuchem23}{van Buchem et al., 2023}). Escape: ZEPHYRUS
(\citeproc{ref-postolec26a}{Postolec,
\LB{20}Lichtenberg, Nicholls, et al.,
2026}). Star: MORS (\citeproc{ref-johnstone21}{Johnstone et al., 2021}).
Tides and orbit: LovePy
\LB{-20}(\citeproc{ref-hay19}{Hay \& Matsuyama, 2019};
\citeproc{ref-nicholls25c}{Nicholls, Guimond, et al., 2025}) and Obliqua
(\citeproc{ref-vandijk26}{van Di\nolig jk, Nicholls, et al., 2026};
\LB{11}\citeproc{ref-vandijk26b}{\kern-.206pt van Di\nolig jk, Farhat, et al., 2026}). Accretion:
Morrigan (\citeproc{ref-kimura25}{Kimura et al., 2025}). Observation and
inference:
\LB{20}petitRADTRANS (\citeproc{ref-molliere19}{Mollière et al.,
2019}; \citeproc{ref-nasedkin24}{Nasedkin et al., 2024}) and a Bayesian
optimisation module
\LB{0}(\citeproc{ref-nicholls26}{Nicholls, Lichtenberg,
Riegler, et al., 2026}) operate on the output and are not
shown.\label{fig:schematic}}
\end{figure}

\FS{20}PROTEUS keeps the coupling between components separate from their
physics, and each
\LB{20}module resides in its own repository with its own
tests and documentation. The framework
\LB{5}itself contains the coupling
loop, the configuration schema, the input and output layers, and
\LB{0}tools
for exploring parameter grids on computer clusters
(\autoref{fig:schematic}).\FS{0}

\FS{-12}In each iteration, the mantle module returns the temperature profile and
melt fraction for the
\LB{-15}current atmospheric boundary condition, and the
structure module updates radius and gravity.
\LB{-18}The accretion, tides, and
star modules then update planet mass, tidal heating, and irradiation,
\LB{20}and escape removes mass under the stellar spectrum. The outgassing
module partitions
\LB{-6}volatiles between melt and atmosphere at the current
melt mass and oxygen fugacity. Finally,
\LB{2}the atmosphere module solves for
radiative-convective equilibrium with the new composition.
\LB{0}The time step
adapts to the most rapidly changing quantity.\FS{0}

\FS{-20}This operator-split approach results in a more complex installation
process, more dependencies,
\LB{-3}and data exchange across Python, Julia,
Fortran, and C code. However, it allows modules to
\LB{-11}be developed and
verified independently, both standalone and within the coupled system,
and
\LB{0}existing codes to be integrated rather than re-implemented. Because
modules with the same
\LB{20}role are interchangeable, the sensitivity to a
modelling choice can be measured within one
\LB{18}framework. Most roles also
have a simplified ``dummy'' module that runs in seconds, which
\LB{0}keeps the
coupled test suite fast and isolates the effect of a single component.\FS{0}

\FS{5}Laboratory data enter PROTEUS as versioned external tables rather than
as code, including
\LB{-18}equations of state, melting curves, gas opacities,
aerosol optical properties, and stellar spectra.
\LB{20}The
\href{https://proteus-framework.org/PROTEUS/Reference/data.html}{tables}
are downloaded from Zenodo and Dataverse and verified on first use, so a
new
\LB{-12}measurement replaces a table and leaves the code unchanged. A new
module implements the
\LB{15}interface of its role and is registered in the
configuration schema. A single validated TOML
\LB{0}file defines each
simulation, which makes every published run reproducible.\FS{0}

\FS{20}Each pull request to PROTEUS or a module runs a fast set of unit tests
with the physics
\LB{20}mocked, and coverage must stay above fixed thresholds.
A nightly suite adds runs of the
\LB{20}actual solvers and the coupled
integration tests. Every new test must include an edge case,
\LB{-10}and physics
tests must also check a physical invariant such as conservation of mass
or energy,
\LB{-20}positivity, or agreement with a reference value. The modules
are also validated against analytic
\LB{-20}limits and against each other where
two implementations of one role exist, such as the magma
\LB{-20}ocean energy
budget in Aragog and in SPIDER
(\citeproc{ref-lichtenberg26}{Lichtenberg, Attia, et al., 2026}). The
interior
\LB{20}structure is validated against other published models up to 20
Earth masses (\citeproc{ref-lichtenberg26}{Lichtenberg,
\LB{20}Attia, et al.,
2026}). The coupled evolution is benchmarked against the other codes in
the
\LB{-19}CHILI intercomparison (\citeproc{ref-lichtenberg26b}{Lichtenberg,
Schaefer, et al., 2026}; \citeproc{ref-chili26}{Nicholls,
Krissansen-Totton, et al.,
\LB{-3}2026}). Finally, the framework is tested
against exoplanet observations (\citeproc{ref-nicholls26b}{Nicholls,
Lichtenberg,}\kern-1.393pt
\LB{-13}\citeproc{ref-nicholls26b}{Chatterjee, et al., 2026};
\citeproc{ref-postolec26b}{Postolec, Lichtenberg, Teske, et al., 2026};
\citeproc{ref-sastre26b}{Sastre, Lichtenberg, Dang,
\LB{20}et al., 2026}) and
the Hadean geological record (\citeproc{ref-vandijk26}{van Di\nolig jk,
Nicholls, et al., 2026}; \citeproc{ref-vandijk26b}{van Di\nolig jk,
\LB{0}Farhat, et
al., 2026}).\FS{0}

\section{Research impact statement}\label{research-impact-statement}

\FS{-20}PROTEUS opened evolutionary models to geochemistries far from the
oxidised mantles usually
\LB{20}assumed for Earth, Venus, and Mars
(\citeproc{ref-lichtenberg21a}{Lichtenberg et al., 2021};
\citeproc{ref-nicholls24}{Nicholls et al., 2024}). Its
\LB{20}simulations have
since revealed phenomena that arise only when planetary subsystems are
\LB{0}coupled, with consequences for Solar System science, exoplanet
astronomy, and astrobiology.\FS{0}

\FS{-20}In Solar System science, PROTEUS connects the magma ocean epoch of the
terrestrial planets
\LB{20}to their geological record. On the Hadean Earth,
feedback between the tides of the young
\LB{-20}Moon and greenhouse forcing may
have set the onset of habitable surface conditions
(\citeproc{ref-vandijk26}{van Di\nolig jk,
\LB{0}Nicholls, et al., 2026};
\citeproc{ref-vandijk26b}{van Di\nolig jk, Farhat, et al., 2026}).\FS{0}

\FS{2}In exoplanet astronomy, the simulations indicate that the interiors of
many low-mass planets
\LB{20}stay molten. Self-limiting feedback between
radiative cooling, tidal heating, and mantle
\LB{14}rheology prolongs magma
ocean epochs (\citeproc{ref-nicholls25c}{Nicholls, Guimond, et al.,
2025}). Above a magma
\LB{-4}ocean, convection can shut down and leave deep
radiative layers in the atmosphere (\citeproc{ref-nicholls25a}{Nicholls,
\LB{-20}Pierrehumbert, Lichtenberg, Soucasse, et al., 2025}). Most rocky
sub-Neptunes are expected to
\LB{-20}retain molten interiors
(\citeproc{ref-calder26}{Calder et al., 2026}), whereas the interior of
a super-Earth contracts as
\LB{-14}it crystallises
(\citeproc{ref-lichtenberg26}{Lichtenberg, Attia, et al., 2026}).
PROTEUS provides predictions for the JWST
\LB{2}lava-planet survey of Sastre,
Lichtenberg, Dang, et al. (\citeproc{ref-sastre26b}{2026}). The
simulations also offer an
\LB{-14}evolutionary interpretation of JWST
observations of TOI-561 b (\citeproc{ref-postolec26b}{Postolec,
Lichtenberg, Teske,
\LB{-15}et al., 2026}) and L 98-59 d
(\citeproc{ref-nicholls26b}{Nicholls, Lichtenberg, Chatterjee, et al.,
2026}), consistent with a
\LB{0}present-day magma ocean on both planets.\FS{0}

\FS{20}For astrobiology, the simulations show which rocky planets can keep
their volatiles at the
\LB{17}surface. On young planets, the balance between
outgassing and escape determines whether
\LB{17}a bare rock or a water- or
carbon-rich atmosphere remains (\citeproc{ref-postolec26a}{Postolec,
Lichtenberg, Nicholls,
\LB{18}et al., 2026}). Late in their evolution, the
atmospheres of highly irradiated super-Earths can
\LB{20}re-inflate through
redox-driven processes (\citeproc{ref-cesario26}{Cesario et al., 2026}),
and sulfur photochemistry
\LB{0}traces the mantle redox state
(\citeproc{ref-panagiotou26}{Panagiotou et al., 2026}).\FS{0}

\section{AI usage disclosure}\label{ai-usage-disclosure}

\FS{12}Generative AI tools have assisted the development of PROTEUS since early
2026, and were
\LB{14}used in the preparation of this paper. We mainly use
Claude Code (Anthropic; Fable, Opus,
\LB{12}and Sonnet model families) to draft
and refactor code, scaffold tests, and revise and extend
\LB{0}documentation.
Human authors steer, review, edit, and validate all AI-assisted output,
make
\LB{0}all design decisions, and are responsible for the content of the
software and of this paper.\FS{0}

\section{Acknowledgements}\label{acknowledgements}

\FS{20}This research was supported by the Netherlands eScience Center (PROTEUS
project,
\LB{20}NLESC.OEC.2023.017), the Branco Weiss Foundation, the Alfred P.
Sloan Foundation
\LB{-20}(AEThER, G-2025-25284), and the NWO NWA-ORC PRELIFE
Consortium (NWA.1630.23.013).
\LB{20}It was further supported by the European
Research Council (ERC) under the European
\LB{-16}Union's Horizon Europe
research and innovation programme (MagmaWorlds, 101219807). TL
\LB{20}acknowledges NASA's Nexus for Exoplanet System Science research
coordination network
\LB{-9}(Alien Earths, 80NSSC21K0593). MA is supported by
the Swiss National Science Foundation
\LB{13}through the Postdoc.Mobility
fellowship, grant number 230229. DJB acknowledges support
\LB{-20}from the Swiss
State Secretariat for Education, Research and Innovation (SERI) under
contract
\LB{1}number MB22.00033 (ERC Starting Grant 2ATMO). HN and OS
acknowledge support from
\LB{0}STFC grant UKRI1184. RC acknowledges support
from STFC grant ST/Y509139/1.\FS{0}

\section*{References}\label{references}
\addcontentsline{toc}{section}{References}

\protect\phantomsection\label{refs}

\end{document}